\documentclass[journal]{IEEEtran}
\usepackage{amsmath,amssymb,amsfonts}
\usepackage{amsthm}
\usepackage{graphicx}
\usepackage{textcomp}
\usepackage{cite}
\usepackage{booktabs}
\usepackage{algorithmic}
\usepackage{algorithm}
\usepackage{tikz}
\usetikzlibrary{arrows.meta,positioning,fit,backgrounds}
\definecolor{CustomBlue}{HTML}{0072B2}
\definecolor{DarkerOrange}{HTML}{D55E00}
\usepackage[colorlinks=true,linkcolor=black,citecolor=black,urlcolor=black]{hyperref}
\usepackage{cleveref}
\newtheorem{proposition}{Proposition}
\newtheorem{corollary}{Corollary}

\makeatletter\let\inputrows\@@input\makeatother

\newcommand{\anchors}{\mathcal{A}}    
\newcommand{\ce}{\ell_{\mathrm{CE}}}
\newcommand{\geo}{\ell_{\mathrm{geo}}}

\begin{document}

\title{Auditing Membership-Inference Claims for Geometry-Shaped Encoders}

\author{Shilin Zhang and Kangning Wang\\
School of Electrical and Control Engineering, North China University of Technology, Beijing, China\\
Corresponding author: Shilin Zhang (e-mail: zhangshilin@126.com; ORCID 0000-0003-3034-1538).}

\maketitle

\begin{abstract}
Two training pipelines can release identical classifiers and still receive different membership-inference scores, measured as the area under the receiver operating characteristic curve (AUC). In a DermaMNIST pilot, bitwise-identical releases received white-box AUCs of 0.512 and 0.489 after separate shadow calibration, and most of the gap came from a reversal of score orientation. A defense is commonly evaluated by fitting a separate scorer to models trained with it, so a reported difference can reflect changes in both the release and the evaluator. We audit class-conditional geometry shaping by crossing the released models with both scorers and repeating the comparison at the selected checkpoint, a fixed epoch, and matched validation accuracy. Across five paired seeds on SVHN, the matched comparison gives an AUC decrease of about 0.026 under either fixed scorer and under separate scoring. On PathMNIST the decrease is smaller, and the paired interval includes zero when each arm uses its own scorer. At matched target false-positive rates the true-positive rates of both arms are near zero, so the AUC difference is not an operational low-false-positive improvement.

\end{abstract}


\section{Introduction}\label{sec:introduction}
\IEEEPARstart{T}{wo} training pipelines can release the same classifier and still receive different membership-inference AUCs. In a DermaMNIST pilot both arms selected epoch 2: the encoder and head weights, the target indices and the target audit features are bitwise identical, yet the reported white-box AUC is 0.5119 for one arm and 0.5040 for the other, and 0.4888 at a higher dose, where most of the gap comes from a reversal of score orientation. The difference comes from the shadow-fitted scorer. A comparison of two objectives can therefore mix a change in the released model with a change in the rule used to score it.

Fitting a separate scorer to models trained with the defense is standard practice, and it is the right choice when the defense changes the distribution that shadows must mimic. When each training arm is evaluated with its own fitted scorer, the two reported AUCs leave unresolved how much of the difference follows the released model and how much follows the scoring rule. We study the class-conditional geometry objective introduced by Manifold Compactness for Privacy (MCP) \cite{zhang2026mcp} and denote the calibrated geometry arm by CRISP (Compact Representation for Intrinsic Structural Privacy). Relative to that system, this paper contributes the calibration and the measurement. We fix the dose by the encoder gradient ratio on the first geometry batch of each epoch, use scale-free relative kernel weights whose stability we prove and verify, and correct the geometry implementation (clamped nonconvexity, calibrated bandwidth, bounded anchor budget). We then cross-score the released models against both scorers under three release rules and report matched evidence on three datasets. The objective is specified in full in Section~\ref{sec:method} so that the audit can be read without the earlier paper.\footnote{The geometry objective and its training protocol appeared in \cite{zhang2026mcp}; the dose calibration, implementation corrections, cross-scoring audit, release rules and matched evidence are new to this paper.}

We cross each released model with both scorers and repeat the comparison under three release rules: the actual release, a fixed epoch, and a validation-matched epoch. Holding the scorer fixed and exchanging the release isolates the model change; holding the release fixed and exchanging the scorer isolates the scoring change; the per-arm diagonal is the quantity usually reported. The design also yields an interaction term that states how much the two changes depend on each other.

On SVHN the matched decrease survives all three readings: about 0.026 AUC with either scorer fixed and 0.0265 with per-arm scoring, over five paired seeds. On PathMNIST the matched decrease is smaller, and its per-arm interval includes zero. A dose fixed by the encoder gradient ratio puts the intervention in a common unit across the datasets we evaluate, and a half-dose point trades 0.033 AUC for 0.71 accuracy points. Redrawing the shadow panel with the model fixed moves the AUC by about 0.008, so scorer variability is itself measurable. Table~\ref{tab:contrib} maps each contribution to the experiment that supports it.

\begin{table}[t]\centering\small
\caption{Contributions and their evidence.}\label{tab:contrib}
\begin{tabular}{p{.24\columnwidth}p{.66\columnwidth}}\hline
Contribution & Evidence\\\hline
Dose-calibrated objective & Encoder-gradient dose fixed on the first geometry batch of each epoch; relative weights bounded in $(0,10]$ (supplement Proposition~1); corrected nonconvexity, bandwidth and anchor implementation.\\
Geometry against alternative regularizers & Four non-geometric families (spectral normalization, SAM, entropy minimization, supervised contrastive) plus label smoothing on the same harness: the geometry arm has the lowest fixed loss-score AUC, SAM is the only other effective one, and compactness alone reproduces the geometry value (Section~\ref{sec:artifacts}, supplement Table~S7).\\
Scorer-exchange and release-rule audit & Derma counterexample (Table~\ref{tab:derma}); three-rule cross-scoring over five paired seeds per dataset (Table~\ref{tab:crosscontrasts}; supplement Tables S1--S3).\\
Error budget and orientation gauge & Exact decomposition of the per-arm difference; the scorer term is bounded by the measured ROC gap; negating scores maps $a$ to $1-a$, so orientation is part of the specification (Section~\ref{sec:budget}, Table~\ref{tab:budget}).\\
Matched-rule evidence & SVHN stable across the three scorings; PathMNIST smaller and scorer-dependent (Section~\ref{sec:cross2}).\\
Artifact provenance & Hash-bound checkpoints and replay states, identical candidate indices (supplement Tables S1--S3); retrospective validation-drop screen with six hits and six false alarms.\\\hline
\end{tabular}\end{table}

We study downstream membership in a residual encoder and linear head trained on frozen features, so the input representation and split stay fixed within each comparison. Measurements of the published policies are reported separately from target-only replays. The headline numbers refer to the validation-selected release under each training policy. Section~\ref{sec:related} reviews related work, Section~\ref{sec:method} defines the audit and the objective, Section~\ref{sec:exp} reports the experiments, and Section~\ref{sec:limit} discusses limitations.

\begin{figure*}[t]\centering
\includegraphics[width=.95\textwidth]{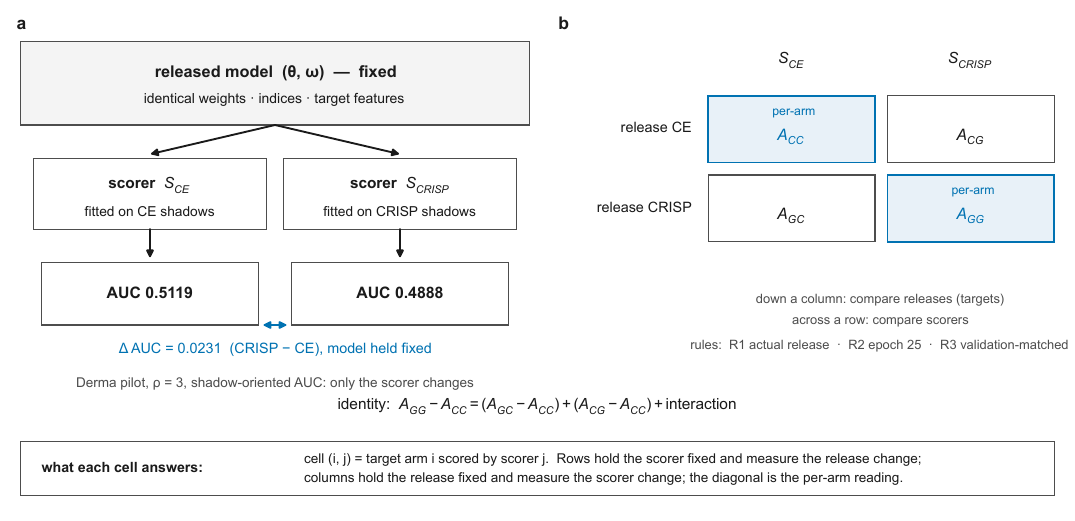}
\caption{The cross-scoring audit. (a) Two pipelines can release the same weights and be scored by different shadow-fitted scorers; in the Derma pilot at $\rho=3$ the shadow-oriented white-box AUC changes from 0.5119 to 0.4888 (CRISP $-$ CE $= -0.0231$) with the released model, the target indices and the target audit features held fixed. (b) Crossing both released models with both scorers separates the release change from the scorer change: down a column, compare releases (targets); across a row, compare scorers. The highlighted diagonal is the per-arm reading usually reported, and the identity decomposes the per-arm difference into the two single-factor terms and an interaction. The three release rules fix which checkpoints enter the cells.}
\label{fig:audit}
\end{figure*}

\section{Threat Model and Release Interface}\label{sec:threat}
The data owner trains a residual MLP encoder and a linear classifier on cached 768-dimensional ViT-B/16 features \cite{dosovitskiy2021vit}. The released state dictionaries map the cached feature of an image to a 64-dimensional latent and then to class posteriors. The secret is inclusion in the downstream target training split. All comparisons condition on the cached feature pipeline; they give no estimate of membership in upstream pretraining. Fig.~\ref{fig:interface} (Section~\ref{sec:method}) summarizes the interface: the extractor and cached features are shared, only the encoder and head are trained and released, geometry acts on the encoder during training, and the audit layer runs on the release rule and the scorer.

The black-box evaluator receives posterior scores. The white-box evaluator can also inspect the released weights and compute input-feature gradients. The evaluation assumes labeled candidates, knowledge of the feature representation and training procedure, and an auxiliary pool from the same sampling protocol. Training membership, optimizer state, training anchors, and target split indices are private to the data owner. We distinguish the prescribed dose, which describes the protocol, from its realized batch coefficients. No privacy budget is specified.

\paragraph{Partition and calibration.} A seed defines disjoint class-stratified reference, validation, target training, target non-member and shadow pools. Each shadow draws approximately two thirds of each class from the shared shadow pool, independently across models; these shadow training sets overlap. The protocol separates the shadow models used to fit a score from those used for calibration and separately partitions candidate identities for those tasks. The orientation and transferred threshold are set on held-out shadow data. An oracle ROC evaluated on labeled targets describes the ranking at its attainable operating points. Threshold transfer is evaluated separately by counting false and true positives on targets. Repeated queries scored by the same shadows share calibration uncertainty.

\paragraph{Owner-side diagnostics.} The data owner can compare group summaries after evaluation labels are unblinded. Such summaries measure a property of known groups. Whenever a diagnostic uses membership indices to construct a reference geometry, it is labeled privileged and excluded from the attacker comparisons. For the reference-only residual and centroid checks, the common reference set is reserved before evaluation and disjoint from both scored groups.

\section{A Dose-Calibrated Geometry Objective}\label{sec:method}
\subsection{The four audit cells and the release rules}\label{sec:cells}
\begin{figure*}[t]\centering
\includegraphics[width=\textwidth]{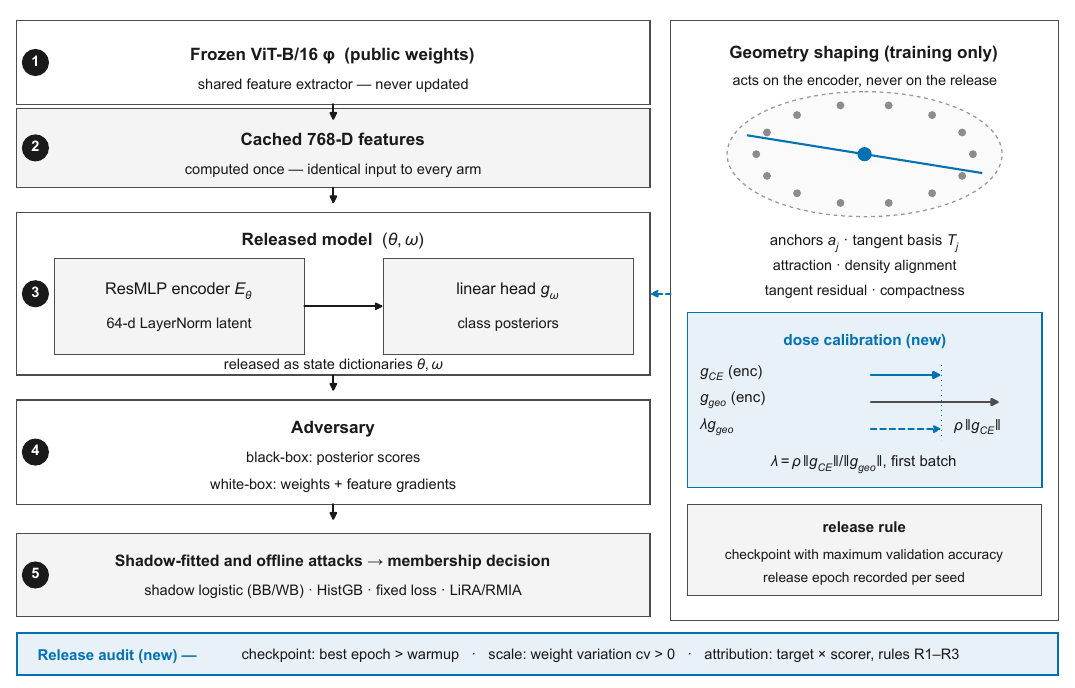}
\caption{Release interface and threat model. A frozen ViT-B/16 extractor provides cached 768-D features shared by every arm. Only the downstream ResMLP encoder $E_\theta$ and linear head $g_\omega$ are trained; their state dictionaries $(\theta,\omega)$ are the released object. Class-conditional geometry shaping acts on the encoder during training only, at a dose fixed on the first geometry batch of each epoch, $\lambda=\rho\|g_{\mathrm{CE}}^{\mathrm{enc}}\|/\|g_{\mathrm{geo}}^{\mathrm{enc}}\|$; the inset shows the resulting scale, $\|\lambda g_{\mathrm{geo}}^{\mathrm{enc}}\|=\rho\|g_{\mathrm{CE}}^{\mathrm{enc}}\|$. The adversary observes posterior scores (black-box) or the weights with feature gradients (white-box) and applies shadow-fitted or offline attacks.}
\label{fig:interface}
\end{figure*}

The audit is defined by the four cells of Fig.~\ref{fig:audit}. Let $A_{ij}$ be the white-box AUC of target arm $i$ scored by the scorer fitted on arm $j$'s shadows, where a scorer is the membership attack model fitted on shadow-model scores, with $i,j\in\{\mathrm{CE},\mathrm{CRISP}\}$. The diagonal is the per-arm reading usually reported. Holding the scorer fixed and exchanging the release is read down a column, $A_{GC}-A_{CC}$ under the CE scorer and $A_{GG}-A_{CG}$ under the CRISP scorer. Holding the release fixed and exchanging the scorer is read across a row, $A_{CG}-A_{CC}$ for a CE target and $A_{GG}-A_{GC}$ for a CRISP target. The interaction $A_{GG}-A_{GC}-A_{CG}+A_{CC}$ states how much the two changes depend on each other. Each scorer is fitted on 24 shadow models of its own arm and oriented on eight held-out shadows; cross cells apply the scorer unchanged to the other arm's target features over identical candidate and target indices. Three release rules fix which checkpoints enter the cells: R1 uses each arm's archived release; R2 replays both arms at epoch 25; R3 replays clipped CE at the epoch whose validation accuracy is closest to the archived CRISP release (ties to the earliest epoch) and uses the archived CRISP release. Under R2 and R3 the scorers remain the archived ones, so only the target checkpoints change. Fig.~\ref{fig:interface} shows the release interface: a frozen extractor provides cached features, the encoder and head are trained and released, and geometry shaping acts on the encoder during training.

\subsection{Audit algebra and error budget}\label{sec:budget}
The four cells obey an identity that fixes what a reported difference can mean. Write $A_{ij}$ for the AUC of target arm $i$ scored by the scorer fitted on arm $j$, $i,j\in\{C,G\}$.
\begin{proposition}[Decomposition]\label{prop:decomp}
$A_{GG}-A_{CC}=(A_{GC}-A_{CC})+(A_{GG}-A_{GC})$. The per-arm reading equals the release difference at a fixed scorer plus the scorer difference at a fixed target.
\end{proposition}
\begin{proof}
Add and subtract $A_{GC}$.
\end{proof}
\begin{proposition}[Orientation gauge]\label{prop:gauge}
For any score vector $s$, $\mathrm{AUC}(-s)=1-\mathrm{AUC}(s)$. If the orientation is the sign of the held-out shadow AUC, a different held-out panel can flip it and map a reported target AUC $a$ to $1-a$ without changing the model or the raw scores. A reported AUC is identified only relative to $(\sigma,I,\pi)$.
\end{proposition}
At $\rho=3$ on Derma the raw target AUCs are $0.5119$ and $0.5112$, and the CRISP held-out shadow AUC is $0.4882$. The orientation is therefore $\sigma=-1$, the reported AUC is $1-0.5112=0.4888$, and the exact budget is $\Delta R=-0.0007+(1-2\times0.5112)=-0.0231$; $97\%$ of the reported gap is the orientation term. Resampling the eight calibration shadows 300 times flips the orientation in $40\%$ of draws at $\rho=1$ and $59\%$ at $\rho=3$, with target-AUC standard deviations of $0.008$ (orientation fixed) and $0.010$ (re-derived).
\begin{proposition}[Scorer bound]\label{prop:roc}
For two scorers applied to the same candidates, $|A_1-A_2|\le\sup_{u\in[0,1]}|\mathrm{ROC}_1(u)-\mathrm{ROC}_2(u)|$. Because AUC is invariant under strictly increasing rescalings of the score, distributional distances such as total variation or KS are not the right modulus and can be vacuous.
\end{proposition}
\begin{proof}
$\mathrm{AUC}=\int_0^1\mathrm{ROC}(u)\,du$ with $u$ the false-positive rate.
\end{proof}
The supremum is computed exactly at the union of the two empirical ROC breakpoints, where the piecewise-linear difference attains its maximum.
\begin{proposition}[Release sensitivity]\label{prop:release}
For one arm, changing the rule moves its AUC by at most that arm's per-epoch AUC range. When both arms can swap checkpoints, as under R2 and R3, the conservative bound on the per-arm difference is the sum of the two ranges. Without per-epoch AUCs the release component is not identified from validation data alone; we report the R1--R3 spread instead of a point estimate.
\end{proposition}
\begin{corollary}[Error budget]\label{cor:budget}
Contrasting every term against the common reference $(A_{CC})$,
\[
\begin{aligned}
\Delta_{\text{reported}}&=(A_{GC}-A_{CC})+(A_{CG}-A_{CC})+I,\\
I&=A_{GG}-A_{GC}-A_{CG}+A_{CC},
\end{aligned}
\]
so the release term at a fixed scorer, the scorer term at a fixed target and their non-additivity are each counted once. $|A_{CG}-A_{CC}|$ and $|A_{GG}-A_{GC}|$ are bounded by the ROC gap, and the release term is reported over rules.
\end{corollary}
For PathMNIST seed 11, $A_{CC}=0.5606$, $A_{CG}=0.5580$, $A_{GC}=0.5334$ and $A_{GG}=0.5358$: the release term is $-0.0272$, the scorer term $-0.0026$, the interaction $+0.0050$, and their sum is the per-arm difference $-0.0248$. These are contrasts given two specific scorers: with the scorer fixed, the remaining difference still mixes accuracy, confidence and gradient structure between the released models. Table~\ref{tab:budget} evaluates the budget on the actual-release cells. The observed scorer terms average 0.0026 on PathMNIST and 0.0020 on SVHN, below their exact ROC-gap bounds (0.0144 and 0.0121). The release rule moves the per-arm difference from $-0.0195$ to $-0.0094$ on PathMNIST and from $-0.0697$ to $-0.0265$ on SVHN. Proofs and numerical notes are in the supplement (Appendices A--B).

\begin{table}[t]\centering\scriptsize
\caption{Measured error budget (actual-release cells, five seeds). Per-arm and the two scorer terms are the R1 contrasts; the ROC gap is the mean of $\sup_u|\mathrm{ROC}_C-\mathrm{ROC}_G|$ over seeds, and it bounds the scorer term. The last column is the per-arm difference after validation matching (R3).}\label{tab:budget}
\setlength{\tabcolsep}{2pt}
\begin{tabular}{lrrrrr}\hline
Dataset & per-arm & $S_{CE}$ tgt & $S_{CRISP}$ tgt & ROC gap & R3 per-arm\\\hline
PathMNIST & $-0.0195$ & $-0.0009$ & $+0.0040$ & $0.0144$ & $-0.0094$\\
SVHN & $-0.0697$ & $-0.0032$ & $+0.0004$ & $0.0121$ & $-0.0265$\\
\hline
\end{tabular}\end{table}

\subsection{Anchors and density scores}
Geometry acts on the encoder after a four-epoch CE warmup. For each class, the implementation uses evaluation-mode training latents to sample an anchor set $\anchors$ and precomputes a local orthonormal tangent basis $T_j$ for each anchor $a_j$ from its neighbors. The usual anchor budget for a class with $N_c\ge5$ is $\min(N_c,\max(256,\lfloor0.1N_c\rfloor))$. Anchors are fixed between the first geometry epoch and the final-epoch re-audit. The loss is evaluated on training-mode latents. Thus the sampled neighborhood of a training example can differ from its evaluation-mode neighborhood.

Write $K_h(z,a)=\exp[-\|z-a\|^2/(2h^2)]$. The sample score at $z_i$ and anchor score at $a_j$ are
\begin{align}
p_i&=\frac{1}{3|\anchors|}\sum_{b\in\{1/2,1,2\}}\sum_{a\in\anchors}K_{bh}(z_i,a),\\
q_j&=\frac{1}{|\anchors|}\sum_{a\in\anchors}K_{h_A}(a_j,a).
\end{align}
The anchor score includes the self-kernel and uses the bandwidth $h_A$ from the class-latent KDE. The loss bandwidth $h$ is recalibrated on the sampled anchors. For nondegenerate inputs, it is the larger of $10^{-3}$ and half the off-diagonal median pairwise anchor distance divided by $1+2u_c$, where $u_c$ is the nonnegative class curvature. With the floor inactive the median pair has kernel value $\exp[-2(1+2u_c)^2]$ at bandwidth $h$. The optional dropout-based bandwidth floor is off in the primary contrasts.

\subsection{Relative weighting and the four terms}
Let $m=\max(10^{-12},\operatorname{med}_i p_i)$ within the class and batch, $s=\max(10^{-12},\operatorname{med}_j q_j)$, and $\pi(i)$ be the nearest anchor. Define
\begin{equation}
w_i=\frac{m}{p_i+0.1m},\qquad A_i=\frac{s}{q_{\pi(i)}+0.1s}.\label{eq:sf}
\end{equation}
Both weights lie in $(0,10]$ for finite nonnegative scores. Multiplying all $p_i$ by $c>0$ changes the numerator to $cm$ and the denominator to $c(p_i+0.1m)$ when the floor is inactive on both sides. This cancels exactly. The anchor scores admit an independent common multiplier. Bandwidth, dimension and dropout can change relative scores. The batch median participates in automatic differentiation: an example contributing to that median can affect the weights of other examples.

Set $d_i=z_i-a_{\pi(i)}$, $L_i=\log(1+\|d_i\|^2)$, and let angular brackets denote a mean over examples of the class in this batch. The class loss is
\begin{align}
\geo^{(c)}={}&\langle w_i A_i L_i\rangle+\lambda_c\langle w_i L_i\rangle \nonumber\\
&+\alpha_c\langle w_i\log(1+|q_{\pi(i)}/s-p_i/m|)\rangle \nonumber\\
&+\beta_c\left\langle\log(1+\|(I-T_{\pi(i)}T_{\pi(i)}^\top)d_i\|^2)\right\rangle .
\label{eq:geo}
\end{align}
Attraction and compactness share the nearest-anchor displacement; only attraction includes the anchor weight. With clipped nonconvexity $v_c\in[0,1]$ and local dimension estimate $d_c$, the coefficients are $\lambda_c=0.05(1+2v_c)$, $\beta_c=0.05(1-v_c)$, and $\alpha_c=0.1(1+d_c/2)$. The loss $\geo$ averages $\geo^{(c)}$ over classes present in the batch. This class-specific $d_c$ is distinct from the participation ratio of the cached feature covariance used in the projection experiment.

\subsection{Dose and update}\label{sec:dose}
On the first geometry batch of each epoch we compute the encoder gradients of CE and the class-averaged geometry loss on the same forward pass. The coefficient applied to that batch and the remaining batches of the epoch is
\begin{equation}
\lambda=\rho\,\frac{\|g_{\rm CE}^{\rm enc}\|_2}{\|g_{\rm geo}^{\rm enc}\|_2}.\label{eq:dose}
\end{equation}
A zero geometry gradient skips the geometry contribution at calibration. For nonzero finite norms the runner checks the pre-clip ratio against $\rho$ to tolerance $10^{-4}\max(1,\rho)$. The combined encoder gradient from $\ce+\lambda\geo$ is clipped at norm one before the Adam step; the head receives the CE gradient. A last-batch probe records drift. The calibrated mode directly uses $\lambda$ on the first batch and omits the legacy adaptive coefficient. A prescribed $\rho$ thus specifies a measurable local condition, even when the realized ratio changes later in the epoch.

\subsection{Run checks}\label{sec:audit}
Numerical checks on smoke runs cover finite loss, variation in weights and encoder gradients, calibration and telemetry completeness. A separate release diagnostic records whether the selected epoch is at or before warmup. We retain these cases in the release-policy results. Margins, representation summaries and release quality are evaluated independently of the first-batch identity.

\section{Experiments}\label{sec:exp}
\subsection{Protocol and statistical units}\label{sec:setup}
We use class-stratified splits of cached image features from PathMNIST and DermaMNIST \cite{medmnist2023}, SVHN \cite{netzer2011svhn}, MNIST \cite{lecun1998mnist} and the CIFAR datasets \cite{krizhevsky2009cifar}. The CIFAR-100 subset consists of 20 fine labels $0,5,\ldots,95$ remapped to consecutive integers. Derma uses labels 2, 4 and 5. Table~\ref{tab:sizes} gives the exact per-class counts. For Derma the two-thirds shadow subsample yields 106 examples per class versus 80 target training examples; this pilot is retained as a checkpoint case study.

\begin{table}[t]\centering\small
\caption{Per-class partitions. The shadow column is the shared auxiliary pool before resampling.}\label{tab:sizes}
\setlength{\tabcolsep}{3pt}
\begin{tabular}{lrrrrr}\hline
Dataset & Ref. & Val. & In & Out & Shadow\\\hline
PathMNIST & 400&400&1200&1200&1800\\
MNIST, CIFAR-10 & 400&400&1200&1200&1800\\
SVHN &400&400&1100&1100&1650\\
CIFAR-100 subset &50&50&114&114&171\\
Derma subset &40&40&80&80&160\\\hline
\end{tabular}\end{table}

The CIFAR-configured residual MLP uses a 64-dimensional LayerNorm output, dropout 0.3, batch size 1024, and independent Adam optimizers for the encoder and linear head. The training budget is 25 epochs, of which four are CE warmup. The primary policy selects the first checkpoint attaining maximum validation accuracy. Ordinary CE uses no gradient clipping. The shaped arm clips the encoder after warmup. Below we explicitly compare with clipped CE. The archived evaluations use 32 shadow models (24 fit, eight held out for calibration). The five standard seeds are 11, 23, 37, 41 and 59; CIFAR-10 at $\rho=1,3$ has five additional seeds. Counts for pilots and offline reference comparisons are stated separately.

The primary endpoint is the shadow-oriented white-box AUC of the selected target classifier. We subtract the CE value within each seed, after verifying the split hash, and report the mean and a nominal two-sided Student interval over seed differences. Accuracy changes are computed on the same target non-members, in percentage points (pp). Seeds are the units of replication. The intervals are pointwise; the grid was explored across doses and datasets. A dose at which an interval first excludes zero is sensitive to the tested grid and precision.

\subsection{A counterexample: identical weights, different AUC}\label{sec:derma}
The Derma pilot releases the same checkpoint in both arms. Both arms selected epoch 2, the encoder (20 tensors) and the head (2 tensors) are bitwise identical, the target member and non-member indices are identical, and the target audit features are identical. Only the shadow scoring differs, yet the saved white-box AUC moves from 0.5119 to 0.5040 at $\rho=1$ and to 0.4888 at $\rho=3$ (Table~\ref{tab:derma}). At $\rho=3$ the raw target AUCs are 0.5119 and 0.5112, a difference of $-0.0007$. The CRISP scorer's raw held-out shadow AUC is 0.4882, so the calibration rule negates its scores; the oriented target AUC then becomes 0.4888, and about 97\% of the reported $-0.0231$ comes from that orientation step. A reported AUC difference can therefore be produced without any change in the released weights, and reporting one requires stating the score orientation along with the scorer. Any comparison of two training objectives inherits this ambiguity unless the scorer, its orientation and the release rule are held fixed.

\begin{table}[t]\centering\small
\caption{Derma counterexample (single seed, 240 members and 240 non-members per arm). Both arms released epoch 2; the encoder (20 tensors), the head (2 tensors), the target indices and the target audit features are bitwise identical. The scorer orientation is fixed on the held-out shadows: at $\rho=3$ the CRISP scorer's raw held-out AUC is below one half, so its scores are negated. Most of the reported gap therefore comes from the orientation step, not from a change in the released model.}
\label{tab:derma}
\footnotesize
\setlength{\tabcolsep}{3pt}
\begin{tabular}{lcc}
\hline
 & $\rho=1$ & $\rho=3$ \\
\hline
Released epoch (CE / CRISP) & 2 / 2 & 2 / 2 \\
Encoder + head tensors identical & 20 + 2 & 20 + 2 \\
Target indices / audit features equal & yes & yes \\
Maximum $|\Delta|$ shadow features & 5.60 & 5.60 \\
Raw target AUC (CE / CRISP) & 0.5119 / 0.5040 & 0.5119 / 0.5112 \\
Shadow orientation (CE / CRISP) & +1 / +1 & +1 / $-1$ \\
Oriented target AUC (CE / CRISP) & 0.5119 / 0.5040 & 0.5119 / 0.4888 \\
Reported $\Delta$AUC (CRISP $-$ CE) & -0.0079 & -0.0231 \\
\hline
\end{tabular}
\end{table}

\subsection{Cross-scoring protocol and matched results}\label{sec:cross2}
Derma holds the target fixed and reveals a scorer-only difference. We next cross targets and scorers in settings where both vary. The four cells of Section~\ref{sec:cells} are computed under the three rules (supplement Table~S1). The dose table and the matrix use different archived CE arms: the ordinary CE release for the dose rows and the clipped-CE release for the matrix, both bound in supplement Table~S3. Refitting each arm's scorer on its own archived shadows reproduces the archived AUC exactly, with a maximum deviation below $10^{-6}$ in all ten release records, and the fixed loss-score cells of R2 and R3 reproduce Table~\ref{tab:controls} exactly.

\begin{table}[t]\centering\footnotesize
\caption{Validation-matched white-box contrasts, CRISP minus clipped CE, in units of $10^{-3}$ AUC. Each column holds one scorer fixed and exchanges only the released model; the last column scores each arm with its own fitted scorer. Five paired seeds; brackets are 95\% paired $t$ intervals. The full matrix, all three release rules, the interaction and the artifact provenance are in the supplement.}
\label{tab:crosscontrasts}
\setlength{\tabcolsep}{2.5pt}
\begin{tabular}{lccc}
\toprule
Dataset & fixed CE & fixed CRISP & per-arm \\
\midrule
PathMNIST & -13.4 [-21.5,-5.4] & -9.0 [-18.2,+0.2] & -9.4 [-19.5,+0.7] \\
SVHN & -26.9 [-40.7,-13.1] & -25.4 [-38.8,-12.0] & -26.5 [-40.4,-12.6] \\
\bottomrule
\end{tabular}
\end{table}

At validation matching, the SVHN decrease is larger and consistent across the tested scorings: $-0.0269$ ($[-0.0407,-0.0131]$) with the CE scorer fixed, $-0.0254$ ($[-0.0388,-0.0120]$) with the CRISP scorer fixed, and $-0.0265$ ($[-0.0404,-0.0126]$) with per-arm scoring; leaving out any one seed keeps the mean between $-0.0285$ and $-0.0219$. On PathMNIST the decrease is smaller and the estimate depends more on the scoring setup: $-0.0134$ ($[-0.0215,-0.0054]$), $-0.0090$ ($[-0.0182,+0.0002]$) and $-0.0094$ ($[-0.0195,+0.0007]$), the last interval including zero. These comparisons describe the two datasets separately; whether an interval includes zero does not by itself establish a difference between them. Matching the shadows to the same release rule as the target leaves the SVHN per-arm decrease at $-0.0268$ ($[-0.0311,-0.0225]$), essentially unchanged from the target-only match but with a narrower interval (supplement Table~S9). Exchanging only the scorer moves the AUC by $-0.0004$ ($[-0.0026,+0.0018]$) on a CE target and by $+0.0040$ ($[-0.0003,+0.0083]$) on a CRISP target on PathMNIST, with single-seed magnitudes up to 0.0090. Scorer exchange can therefore change the reported AUC even when the target is fixed. The matrix identifies a release-model difference that is stable on SVHN and scorer-dependent on PathMNIST; it does not isolate a geometric mechanism, because the exchanged checkpoints also differ in calibration, confidence and gradient structure. The actual-release rule shows the same pattern with larger magnitudes (supplement Table~S2).

To locate the scorer component, we redrew the auxiliary panel with the released model fixed. Twenty size-matched subsets of the archived shadows move the white-box AUC by 0.0005 standard deviation, whereas five independently retrained panels of ten shadows move it by 0.0074 on PathMNIST (range 0.512--0.529) and 0.0078 on SVHN (0.551--0.570). Across five newly trained panels, AUC varied more than across size-matched subsets of a single archived panel. The comparison does not separate training seeds from shadow membership masks, because both change when a panel is retrained; the single-seed scorer term of 0.0090 is consistent with the larger spread. The panel uses eight fitting and two orientation shadows, so we read it as a spread estimate, not as a replacement for the archived scorer.

The four cells admit an exact budget (Section~\ref{sec:budget}). The per-arm difference is the release difference at a fixed scorer plus the scorer difference at a fixed target, with an interaction term. The release difference is stable across scorer families: refitting the matrix with HistGB and LDA changes the per-arm value by at most 0.002 on PathMNIST and 0.010 on SVHN relative to the logistic scorer, whereas the SVHN scorer-exchange term on a CRISP target grows from $+0.0004$ to $+0.0087$ under HistGB (supplement Table~S6). The scorer term is bounded by the maximal vertical gap between the two ROC curves on the same candidates, measured at 0.0139 on PathMNIST and 0.0116 on SVHN; the observed terms average 0.0026 and 0.0020, with a single-seed maximum of 0.0090. Orientation belongs to the scorer specification: negating scores maps an AUC $a$ to $1-a$, which is how the Derma gap arises and why Table~\ref{tab:derma} separates raw and oriented values. The release term depends on the rule and is reported as the R1--R3 spread rather than as a point estimate (Table~\ref{tab:budget}).

\subsection{Dose, utility and the release decision}\label{sec:law}
We checked the 83 paired comparisons against 124 distinct raw-score archives. Across the 166 arm entries, AUCs recomputed from stored float32 scores agreed with the recorded values to within $5.8\times10^{-7}$. Counts of true and false positives at the transferred thresholds matched exactly.
\begin{table*}[t]\centering\small
\caption{Validation-selected release policy. All available pairs are retained. Warm counts CRISP releases selected at or before epoch four. Accuracy differences are percentage points; AUC differences use the $[0,1]$ scale. Single-seed rows are descriptive.}\label{tab:doseall}
\begin{tabular}{lrrrrrr}\toprule
Dataset & $\rho$ & Pairs & $\Delta$AUC & 95\% paired interval & $\Delta$accuracy (pp) & Warm\\\midrule
\inputrows measurements/dose_rows.tex 
\bottomrule\end{tabular}\end{table*}

\begin{figure*}[t]\centering\includegraphics[width=.96\textwidth]{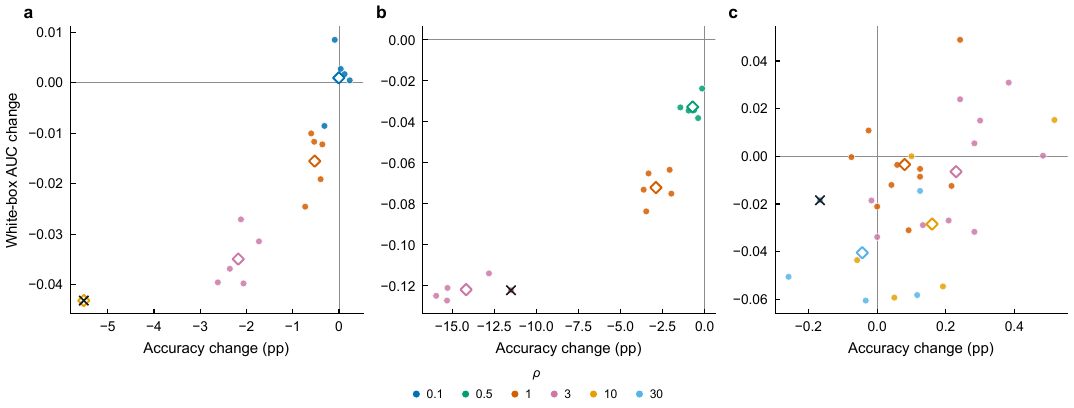}
\caption{Each point is a split-matched seed. Axes show changes from CE in non-member accuracy and white-box AUC. Crosses identify releases selected at or before the end of warmup. Panels have separate scales.}\label{fig:dose}
\end{figure*}

PathMNIST provides the clearest dose sequence (Table~\ref{tab:doseall}). At $\rho=0.1$ the paired interval spans zero. At $\rho=1$ and $3$, all five seeds yield lower white-box AUC, with accuracy losses of 0.53 and 2.18 pp. The $\rho=10$ pilot loses 5.52 pp and releases epoch four. On SVHN the $\rho=1$ decrease in AUC is larger, but accuracy falls 2.90 pp. At $\rho=3$ the policy loses 14.17 pp and one release is a warmup model; that accuracy cost places the point outside practical deployment, leaving $\rho=1$ as the SVHN working point. Figure~\ref{fig:dose} shows the joint outcomes rather than ranking methods by an AUC-to-accuracy ratio with a small denominator.

At $\rho=3$, MNIST shows a modest reduction, whereas uncertainty on the CIFAR-100 subset includes zero. CIFAR-10 shows heterogeneous seed differences even at $\rho=10$. At $\rho=30$ its average accuracy changes little, yet one of five selected releases is from warmup.

An additional SVHN point at $\rho=0.5$ gives $-0.0327$ ($[-0.0394,-0.0261]$) with a 0.71 pp non-member accuracy loss; at $\rho=1$ the reduction is $-0.0721$ for a 2.90 pp loss. The reduction per accuracy point is 0.046 at the half dose and 0.025 at $\rho=1$. The ratio comes from two measured operating points and an archived CE comparator, and we report it as descriptive.

\begin{figure*}[t]\centering
\includegraphics[width=\textwidth]{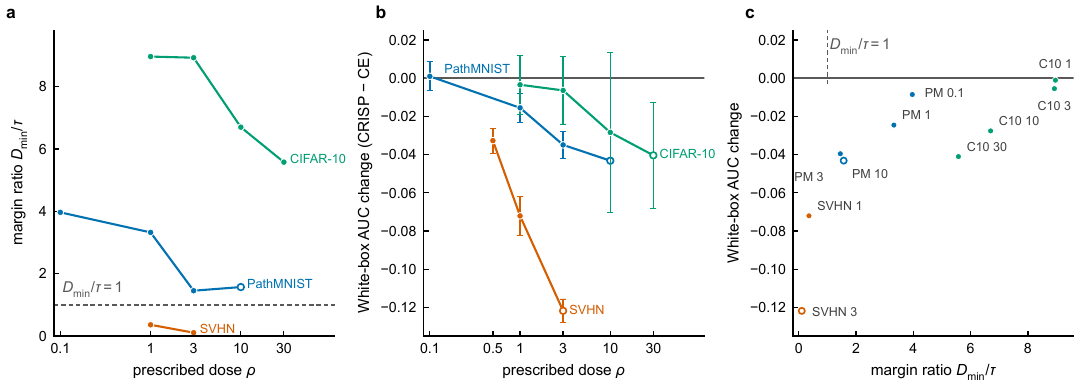}
\caption{Dose, margin ratio and the leakage effect (exploratory). (a) The released-model margin ratio $D_{\min}/\tau$ as a function of the prescribed dose. (b) Primary white-box effect with 95\% paired intervals (five seeds; CIFAR-10 at doses 1 and 3 uses ten). (c) Margin ratio paired with the effect computed on the same seeds (PathMNIST seed 11; SVHN five seeds; CIFAR-10 seeds 11, 23 and 37). The margin and effect runs coincide for SVHN and for CIFAR-10 at doses 1 and 3; for PathMNIST and the CIFAR-10 high doses the margin is measured on a separate pilot run of the same protocol. Open markers denote doses whose released checkpoints include a warmup release (PathMNIST $\rho=10$, SVHN $\rho=3$, and CIFAR-10 $\rho=30$ in panel (b)). Both quantities are measured after training on each run's selected release, so the panels describe an association and not a mediation.}
\label{fig:dosegeom}
\end{figure*}

Figure~\ref{fig:dosegeom} relates the prescribed dose to two post-release observations. The margin ratios average the seeds on which the geometry diagnostic was run, and panel (c) pairs them with effect sizes computed on those same seeds; the margin and effect runs coincide for SVHN and for CIFAR-10 at doses 1 and 3, and are separate pilot runs of the same protocol for PathMNIST and the CIFAR-10 high doses. Panel (b) shows the primary five- or ten-seed effect. The two datasets with the lowest ratios, SVHN at $\rho=1,3$ (0.36 and 0.11), carry the largest reductions, while CIFAR-10 keeps a ratio of 5.58 at $\rho=30$ and still loses 0.0410 AUC on the matched seeds, with one of its five releases selected from warmup. The panels therefore order the datasets without establishing that the margin carries the leakage; a mediation claim would require an intervention that changes the margin at a fixed checkpoint and scorer.

\paragraph{Reference-model and tail measurements.}\label{sec:refatt}
At $\rho=1$ two offline reference scores were also evaluated on three paired seeds. On PathMNIST, the standardized confidence score changed from 0.5799 to 0.5661 AUC and the log-ratio proxy from 0.5859 to 0.5736. On SVHN these changes were 0.7087 to 0.6367 and 0.7137 to 0.6387. The reductions on these two configurations complement the primary white-box endpoint; reference models containing the target candidates were outside the specified auxiliary-data protocol.

Threshold transfer can lead to a different practical interpretation than AUC. At the nominal 0.1\% shadow-calibrated FPR, the five PathMNIST $\rho=1$ pairs produced 128 false positives for CE and 51 for CRISP across 54,000 non-member evaluations per arm, with 206 versus 47 true positives across 54,000 member evaluations. On SVHN, CE and CRISP produced 27 versus 58 false positives and 38 versus 84 true positives (55,000 evaluations per group and arm). Thus the operating thresholds on SVHN differ in both realized FPR and TPR. Counts pool repeated seed evaluations and are descriptive; the seedwise counts are retained alongside the AUCs.

At a matched target false-positive rate the two arms are close to the detection floor: at $1\%$ FPR the TPR is $0.0163$ for CE and $0.0000$ for CRISP on SVHN ($-0.0163$, $[-0.0195,-0.0131]$) and $0.0134$ versus $0.0001$ on PathMNIST ($-0.0134$, $[-0.0158,-0.0109]$); at $0.1\%$ FPR both arms are below $0.002$. The paired differences favour CRISP, but both arms detect almost no members at these rates, so the AUC reduction is not an operational low-FPR improvement; the transferred-threshold counts above describe different operating points rather than a common FPR.

\subsection{Controls, artifacts and diagnostics}\label{sec:artifacts}
\paragraph{Clipping, checkpoint and validation utility.}
An archived PathMNIST arm uses the same encoder clipping as CRISP and trains with CE alone. At $\rho=1$, the five-seed white-box contrast against this clipped comparator is $-0.0195$ (95\% CI $[-0.0243,-0.0147]$). The reduction survives aligning the clipping policy on this dataset. Clipping alone supplies no accuracy match.

We therefore repeated target training on the original CPU host at $\rho=1$ with the same feature files, five seeds, target partitions, minibatch size, optimizer, schedule and clipping rule. We report a common fixed score (negative per-example CE) for these target-only controls. Its AUC compares the same scalar on every checkpoint and requires no new shadow training. This endpoint also permits checkpoint comparisons without conflating changes in target and shadow selection. We report three contrasts: both arms at epoch 25; clipped CE at the epoch selected for the archived CRISP release; and clipped CE at the epoch whose validation accuracy is closest to that release, breaking ties by the earliest epoch. The last rule uses validation accuracy alone. Test utility can still differ, and is reported for each contrast.
\begin{table*}[t]\centering\small
\caption{Target-only controls at $\rho=1$. Each row uses five paired seeds and identical encoder clipping. AUC uses negative CE for every target. The accuracy change is CRISP minus clipped CE in percentage points; the final column is the mean absolute validation-accuracy mismatch in points.}\label{tab:controls}
\begin{tabular}{llrrr}\toprule
Dataset & Comparator rule & $\Delta$ loss-score AUC [95\% CI] & $\Delta$ non-member accuracy & Validation mismatch\\\midrule
\inputrows measurements/controlled_rows.tex 
\bottomrule\end{tabular}\end{table*}

Matching the epoch preserves the direction of the loss-score change on both datasets (Table~\ref{tab:controls}). Matching on validation utility yields a different assessment. On PathMNIST the mean absolute validation mismatch is 0.07 pp; the loss-score AUC difference shrinks to $-0.0009$ and its interval includes zero. On SVHN a difference of $-0.0249$ remains, with a 0.21 pp validation mismatch and a 0.17 pp non-member accuracy loss. Thus the SVHN effect survives this particular target-only comparison. PathMNIST supports a released-model white-box reduction and a much weaker loss-score difference at comparable utility. The fixed loss score and the white-box classifier use different information; the shadow-based endpoint under the same release rules is evaluated in Section~\ref{sec:cross2}.

\begin{table}[!t]
\centering
\caption{Per-seed utility-matched comparison (clipped CE at the epoch minimizing validation mismatch vs the CRISP release). $\Delta$ val and $\Delta$ non-member accuracy are CRISP minus CE, in percentage points; $\Delta$ loss-score AUC is CRISP minus CE.}
\label{tab:perseed}
\footnotesize
\setlength{\tabcolsep}{3pt}
\begin{tabular}{llccccc}
\toprule
Dataset & Seed & CE ep & CRISP ep & $\Delta$val & $\Delta$nm & $\Delta$AUC \\
\midrule
PathMNIST & 11 & 24 & 21 & -0.03 & -0.51 & -0.0034 \\
 & 23 & 17 & 23 & -0.19 & -0.31 & -0.0018 \\
 & 37 & 16 & 22 & -0.03 & +0.03 & -0.0011 \\
 & 41 & 16 & 23 & +0.00 & -0.59 & +0.0004 \\
 & 59 & 13 & 25 & +0.08 & +0.35 & +0.0013 \\
\midrule
SVHN & 11 & 12 & 24 & +0.00 & -0.17 & -0.0167 \\
 & 23 & 13 & 25 & +0.15 & -0.23 & -0.0198 \\
 & 37 & 14 & 24 & -0.33 & -0.21 & -0.0283 \\
 & 41 & 14 & 20 & -0.27 & -0.13 & -0.0413 \\
 & 59 & 14 & 24 & +0.30 & -0.12 & -0.0184 \\
\bottomrule
\end{tabular}
\end{table}

\paragraph{Cheap regularization control.}
Label smoothing provides a widely used, low-cost regularizer, and it is the natural non-geometric baseline for our matched comparisons. We trained it at $\epsilon=0.1$ under the identical protocol: five paired seeds, 32 shadows with eight for calibration, 25 epochs, the same splits, architecture, optimizer, and checkpoint rule; only the training loss changes. At each method's selected release, label smoothing changes white-box AUC by $+0.0056$ ($[-0.0012,+0.0124]$) on PathMNIST and by $-0.0034$ ($[-0.0128,+0.0060]$) on SVHN, with non-member accuracy changes of $+0.08$ and $+0.19$ pp. It therefore does not reproduce the validation-matched decreases of the geometry arm: $-0.0134$ (fixed CE) and $-0.0094$ (per-arm) on PathMNIST, and $-0.0269$ and $-0.0265$ on SVHN. Label smoothing is cheaper in utility but supplies no measurable white-box reduction in this protocol.

\paragraph{Other regularizer families.}
On the same target-only harness (SVHN, five seeds, fixed loss AUC), SAM is the only non-geometric objective that reduces leakage ($0.6032\pm0.0103$ against $0.6300\pm0.0088$ for CE), while spectral normalization ($0.6493$), entropy minimization ($0.6483$) and supervised contrastive training ($0.6399$) do not. The geometry arm gives $0.5643\pm0.0016$, and its compactness term alone $0.5649$. Bounding the gain of the feature map therefore does not reproduce the flattening. The baselines are untuned single implementations on one dataset and endpoint, so we read this as a screen rather than a ranked benchmark (supplement Table~S7).

\paragraph{Retrospective warmup warning.}
A separate diagnostic grid contains 62 dataset--dose--seed records from 17 run directories. Six releases were selected at or before the warmup boundary, including three natural-coefficient smoke runs. A validation accuracy drop of at least 0.5 pp between epochs four and five identified all six, with six false alarms. A cutoff of 1 pp identified the same six with four false alarms. These thresholds were examined on the same grid. Some runs recovered after an early validation decline. We report the operating counts as a retrospective screen and reserve automated stopping, restart rules and generalization to unseen datasets for prospective evaluation.

\paragraph{Numerical conditioning.}
In the historical PathMNIST eight-epoch run with absolute inverse-score weights, the mean total training objective jumped from $3.79\times10^3$ at epoch seven to $2.23\times10^{12}$ at the final re-audit. For the relative-weight natural-coefficient run on the same split these two epoch values were 5.48 and 6.35. In a separate controlled replay on the corrected implementation, changing anchors with model state, batches and dropout mask fixed moved the four-term geometry loss from 14.81 to 18.77. The historical trajectories and the matched-state replay provide different evidence: only the latter holds the model and input noise fixed. Higher precision alone does not remove the scale dependence: float64 extends the kernel exponent range from about 100 to 745, but the calibrated bandwidth already places the median kernel near $\exp(-2)$, and the relativized weights are bounded in $(0,10]$ independently of the absolute density scale (supplement Proposition~1). We therefore train in float32 and reserve float64 for the density diagnostics.

\paragraph{Earlier operating points.}
On PathMNIST the earlier coefficient setting $\gamma=0.01$ gave a mean white-box AUC change of $-0.0223$ with a 1.42 pp accuracy loss. The corrected $\rho=1$ and $\rho=3$ points bracket its measured reduction. These observations describe three distinct privacy--utility operating points. Comparing implementation efficiency at equal utility requires aligning the achieved utility.

\subsection{Does projection modify the treatment effect?}\label{sec:pca}
The original projection experiment fit PCA to the cached feature pool before the downstream split. It tests a transductive representation change shared by all arms. Projection changes participation ratio, variance orientation and baseline leakage together. For the five common seeds at $\rho=3$, we computed the within-seed interaction $(\mathrm{CRISP}-\mathrm{CE})_{\rm PCA32}-(\mathrm{CRISP}-\mathrm{CE})_{\rm original}$ after verifying identical split hashes across all four conditions. On CIFAR-10 the estimate is $-0.0113$ (95\% CI $[-0.0571,0.0345]$, $p=0.531$). The within-PCA contrast alone is $-0.0152$ ($p=0.026$); one of its five CRISP releases is from epoch four. On the CIFAR-100 subset the interaction is $+0.0149$ ($[-0.0175,0.0473]$, $p=0.271$). The paired intervals included zero and allowed effects in either direction, so the effective-rank account is not supported by the interaction design.

\subsection{Representation diagnostics}\label{sec:mech}
We distinguish two historical diagnostics from measurements available under the release interface. One rebuilt anchors from known target training members. Another fit class centroids and tangent spaces to the very non-members used for evaluation. The former uses privileged information; the latter gives the two scored groups different fitting status. Neither estimates the amount of leakage accessible to an external evaluator.

For a symmetric comparison, we froze each archived CE and CRISP classifier and used only the disjoint reference pool to fit the class centroids and the top eight covariance directions. Each reference geometry was then applied without refitting to the two target groups. A separate reference-only check used the original anchor sampling, bandwidth calibration and three fixed geometry scores on the same reference partition.
\begin{table*}[t]\centering\small
\caption{Disjoint-reference geometry scores for validation-selected targets at $\rho=1$ (five paired seeds). Score orientation is fixed beforehand: negative distance for nearest-anchor and local-tangent scores, positive kernel mean, and positive residual norm for the class-level subspace check.}\label{tab:reference}
\begin{tabular}{llrrr}\toprule
Dataset & Score & CE AUC & CRISP AUC & Paired change [95\% CI]\\\midrule
\inputrows measurements/reference_rows.tex 
\bottomrule\end{tabular}\end{table*}

Table~\ref{tab:reference} shows that using a common external reference preserves a sizeable change in all three local scores on SVHN. The nearest-anchor AUC falls from 0.5964 to 0.5381 and remains above 0.5. On PathMNIST the corresponding decrease is only 0.0039. The positive class-residual score on SVHN has AUC 0.4412 for CE and 0.4705 for CRISP. For a score with this orientation, values below 0.5 mean that members tend to have smaller residuals; the movement toward chance weakens that ordering. Similarly, the member minus non-member nearest-centroid accuracy gap changes from 20.33 to 8.85 pp on SVHN and from 5.18 to 4.47 pp on PathMNIST. These observations relate leakage to specific geometric summaries. They do not establish that two latent distributions are identical or that the listed scores exhaust the information in the release.

\paragraph{Signal hierarchy.}
Splitting the white-box score into a best single dimension, an independent (diagonal naive Bayes) combination and a full correlated combination locates the reduction. On the calibrated runs the cross-dimension gain falls by about half on both datasets: $+0.0279$ to $+0.0155$ on PathMNIST (paired $-0.0124$, 95\% interval $[-0.0185,-0.0064]$) and $+0.0178$ to $+0.0080$ on SVHN ($-0.0097$, $[-0.0112,-0.0083]$). The marginal layer is unchanged on PathMNIST ($-0.0024$, $[-0.0054,+0.0005]$) but strongly reduced on SVHN ($-0.0673$, $[-0.0779,-0.0568]$), consistent with the larger SVHN effect and its larger utility cost. The full correlated layer equals the reported white-box endpoint by construction (supplement Table~S5).

Three earlier eight-epoch natural-coefficient pilots yielded mean encoder CE/geometry gradient cosines of $+0.077$, $-0.111$, and $+0.077$. These first-batch measurements cover PathMNIST, SVHN, and CIFAR-10, respectively. They describe the legacy optimization regime; a small cosine alone does not determine the direction or magnitude of an Adam update in the calibrated runs.

\section{Related Work}\label{sec:related}
\paragraph{Membership inference.}
Shadow-model evaluations compare the behavior of known members and non-members of auxiliary models \cite{shokri2017membership,salem2019mlleaks}. Generalization and training loss can themselves reveal differences between the two groups \cite{yeom2018privacy}. Likelihood-ratio and reference-model approaches account for differences in example difficulty \cite{carlini2022lira,zarifzadeh2024rmia}. Access models range from label-only \cite{choquettechoo2021labelonly} to score-based and white-box \cite{sablayrolles2019whitebox}, and attack designs include gradient-based and black-box variants \cite{liu2024gradleaks}; benchmarks compare families across datasets and access settings \cite{niu2025benchmark}, and transfer-learning releases introduce their own leakage structure \cite{wu2024rethinking}. For white-box evaluators, Bayes-optimal strategies are characterized under explicit assumptions on the score distribution \cite{sablayrolles2019whitebox}; our white-box endpoint exposes the weights and feature gradients and is evaluated with shadow-fitted scores rather than an optimality analysis. In this study we retain the recorded shadow-oriented scores and distinguish an offline standardized score and a log-ratio proxy from the full reference-model algorithms. The question concerns membership of the downstream training set under a specified feature-release interface.

\paragraph{Regularization and geometry.}
Adversarial regularization changes the training objective to reduce membership signal \cite{nasr2018adversarial}. Our earlier work examined within-class compactness as a route to privacy preservation \cite{zhang2026mcp}. Related analyses of neural collapse connect class centroids to the classifier decision structure \cite{papyan2020prevalence}, and neural-collapse behavior also interacts with differentially private training \cite{ncdp2024}. Overfitting regimes and overparameterization determine how much generalization gap, and hence how much membership signal, a trained model retains \cite{mallinar2022taxonomy,tan2022parameters}. A centroid model can approximate a classification decision while the released representation still contains other membership-relevant information. We therefore measure predictive utility separately from empirical membership scores.

\paragraph{Reliability of defense evaluations.}
Prior work has documented the sensitivity of privacy-defense evaluations to attack strength, baselines and aggregation \cite{aerni2024evaluations}. Attack hyperparameters \cite{pradhan2025} and unlearning measurements \cite{naderloui2025} are similarly sensitive, and the difficulty of membership inference varies with model and data properties \cite{rezaei2021difficulty}. Early stopping also changes measured leakage \cite{tan2023early,tang2022mitigating}. In geometry-based defenses these mechanisms take a specific form. A validation rule applied to a two-stage schedule can return weights from the first stage after the full training budget is spent; on our grid six of 62 releases do so, and a simple validation-drop rule detects all six. The seed-level release analysis ties that decision to a recorded dose, utility change and empirical AUC. Three lines of work bound the present contribution. Aerni et al. study attack adaptation and evaluation bias in defense evaluations; Tan et al. study early stopping and regularization in relation to membership risk; MCP introduced the geometry objective and its diagnostics. What this paper adds is the calibrated dose and corrected implementation, the measurement that keeps per-arm adaptive evaluation while quantifying how much of a reported difference is produced by exchanging only the scorer, and the effect of the release rule on the attribution.

\section{Discussion}\label{sec:limit}
The release rule is part of the intervention. For a data owner who always releases the checkpoint with maximum validation accuracy, the full paired comparison is the operating result. For a researcher asking what geometry updates do to a trained encoder, a warmup release has had zero exposure. Restricting analyses to successful late releases conditions on an outcome of the treatment and can select easier datasets or seeds. Reporting both release provenance and controlled training comparisons keeps the two questions separate.

The prescribed dose fixes the ratio of encoder gradient norms on the calibration batch; subsequent batches use the same coefficient within an epoch. Neither the epoch-average ratio nor the Adam parameter displacement is set by this identity. Feature-space participation ratio is available before downstream training, CE baseline leakage requires a trained reference classifier and a labeled audit, and released-encoder margins require training the shaped model; these quantities answer questions at different times.

Intervals quantify variation over the sampled training and split seeds, not over new datasets or feature extractors. The dose sweeps and cross-score comparisons are exploratory. The three release rules and the cross-scoring matrix were specified after the dose experiments and are reported as a post-hoc audit: the rules were fixed before the matrix was computed, but neither the rules nor the contrasts were pre-registered. The warmup detector is evaluated retrospectively as a screen. Effect sizes are modest on PathMNIST, where the matched per-arm interval includes zero; we report the fixed-scorer contrasts on both datasets and the SVHN results as the operationally relevant statements.

The measurements concern downstream membership in a released encoder built on a shared, frozen feature extractor; they give no differential-privacy guarantee for the upstream representation or for raw-image training. The reference-model measurements use offline scores on two configurations and three seeds and bound attack coverage; a broader attack suite and other feature extractors remain outside the present scope.

Differential privacy and the present audit answer different questions. DP bounds the worst-case influence of any single example and therefore holds against any attack, whereas a membership AUC is an attack-specific empirical quantity on a fixed scorer and candidate set; neither ranks the other on a single scale. Combining geometry shaping with DP-SGD is not a matter of adding noise to the current loss: the geometry terms depend on batch-level statistics such as the median density and on anchors sampled from the model's own latents, so per-example sensitivity is not bounded. A DP-compatible variant would have to draw anchors and normalizers from a declared public reference set before per-example clipping and noise addition apply, which we leave to future work.

A target-only comparison on the same pipeline places the two mechanisms on one trade-off. Per point of non-member accuracy lost, geometry shaping returns 0.046 AUC at $\rho=0.5$ and 0.025 at $\rho=1$, against 0.0079 for DP-SGD at $\varepsilon=8$ under the shadow protocol and 0.0048 at $\varepsilon=2$ in a pilot (supplement Tables S4 and S8). That advantage is confined to the cheap end of the curve: at a comparable AUC reduction the mechanisms are close ($-0.122$ for a 14.2 pp loss under geometry at $\rho=3$, versus $-0.120$ for a 15.3 pp loss under DP-SGD at $\varepsilon=8$). The $\rho=3$ release includes one warmup checkpoint, and DP carries a worst-case guarantee that an AUC ratio does not measure.

\section{Conclusion}\label{sec:conc}
The paper audits membership-inference claims for geometry-shaped encoders. A counterexample with bitwise-identical released weights shows that the shadow scorer alone can move a reported white-box AUC by 0.0231, mostly through the orientation step; negation maps an AUC $a$ to $1-a$, so the orientation convention belongs to the specification. The reported difference decomposes exactly into a release term, a scorer term and an interaction; the scorer term is bounded by the measured ROC gap, and the release term is reported as the spread over the three rules. Under those rules and both fixed-scorer readings, the validation-matched decrease on SVHN survives at about 0.026, while the PathMNIST per-arm interval includes zero. At matched target false-positive rates both arms are near the detection floor, so the AUC reduction should not be read as an operational low-false-positive improvement. A dose calibrated by the encoder gradient ratio puts the intervention in a common unit across the datasets we evaluate. We recommend that every membership-AUC claim name the released checkpoint, its validation accuracy, the source of the scorer and its orientation.

\section*{Acknowledgment}
This work was supported by the Beijing Municipal Science and Technology Program under the ``Open Competition for Selecting the Best Candidates'' project (No. Z261100003326006). The authors thank the maintainers of MedMNIST and the SVHN and CIFAR datasets.

\bibliographystyle{IEEEtran}
\bibliography{references}

\end{document}